\documentclass[aps,pra,twocolumn,superscriptaddress,nofootinbib,10pt]{revtex4-2}

\usepackage{graphicx}
\usepackage{subcaption}
\usepackage{xcolor}
\usepackage{booktabs}
\usepackage{amsmath}
\usepackage[separate-uncertainty = true, multi-part-units=single]{siunitx}
\usepackage{xspace}

\newcommand{\TEzero}{$\mathrm{TE_0}$\xspace}
\newcommand{\TEone}{$\mathrm{TE_1}$\xspace}
\newcommand{\TMzero}{$\mathrm{TM_0}$\xspace}

\begin{document}

\title{Spectrally reconfigurable, deterministically separated, and high-purity\\integrated photon-pair source}

\author{Tristan Kuttner}
\author{Matthieu Borello}
\author{Rachel Grange}
\author{Robert J. Chapman}

\affiliation{ETH Zurich, Department of Physics, Institute for Quantum Electronics, Optical Nanomaterial Group, Zurich, Switzerland}

\begin{abstract}

Birefringence is often treated as a nuisance in integrated photonics, yet it can be turned into a resource for quantum light sources.
Scalable photonic quantum technologies require pure, indistinguishable, and spatially separated photons at a chosen wavelength, but integrated sources have so far provided these properties only at the expense of one another.
Here, we demonstrate a photon-pair source in thin-film lithium niobate based on Type-II spontaneous parametric down-conversion in a Gaussian-apodized poled waveguide, where the photons are generated in cross-polarized modes, which can be leveraged to dispersion-engineer a high-purity phase-matching process.
The same cross-polarization, combined with the birefringence of lithium niobate, allows us to separate the photons deterministically with an on-chip polarization splitter-rotator and to tune their spectra over a wide range with an integrated micro-heater.
We measure spectral purities of \SI{91.9(0.3)}{\%} from the joint spectrum and \SI{93.3(9.0)}{\%} from the photon statistics, broad tuning of the degeneracy wavelength over \SI{73}{\nm}, as well as a splitting fidelity of \SI{99.8}{\%} of the integrated polarization splitter, while maintaining a source brightness of \SI{9.32}{\MHz/\mW}.
We further demonstrate Hong--Ou--Mandel interference, with a visibility of \SI{93.3(0.3)}{\%} at degeneracy, as well as independent reconfigurability of the signal and idler spectra over the full C-band.
This source can be used towards the integration of on-chip multi-photon interference devices for quantum computing, or spectrally tunable entangled state generation devices for quantum communication.
\end{abstract}

\maketitle

\section{Introduction}
Integrated quantum photonics is rapidly advancing, enabling a wide range of applications including quantum secure communication, enhanced sensing, quantum transduction, and quantum information processing \cite{wang_integrated_2020, holzgrafe_cavity_2020, maeder_thin-film_2026}.
Scaling up integrated quantum photonics for challenging tasks such as quantum computing demands bright, high-purity, and indistinguishable photon sources on a low-loss platform that can host fast reconfigurable gates and single-photon detectors \cite{bartolucci_fusion-based_2023}.
Today's most advanced integrated quantum photonics platforms lack at least one of these aspects.
For example, silicon photonics suffers from two-photon absorption \cite{husko_multi-photon_2013}, silicon nitride lacks the means for intrinsic fast circuit reconfigurability \cite{wang_integrated_2021}, while III-V semiconductors suffer from high propagation losses limiting their scalability \cite{dietrich_gaas_2016}.
Thin-film lithium niobate (TFLN) has emerged as an especially promising candidate for scalable quantum photonics given its large index contrast allowing low-loss dense integration \cite{shams-ansari_reduced_2022}, commercial wafer availability, and most importantly its second-order $\chi^{(2)}$ nonlinearity, which enables three-wave mixing for frequency conversion and spontaneous parametric down-conversion (SPDC) \cite{wang_ultrahigh-efficiency_2018, zhu_integrated_2021, boes_lithium_2023}, as well as ultra-fast electro-optic phase control via the Pockels effect \cite{wang_integrated_2018}.
These processes sit at the heart of many of the recent advances in TFLN quantum photonics, including on-chip entanglement generation \cite{chapman_-chip_2025, finco_time-bin_2024, maeder_programmable_2026, zhao_high_2020, javid_ultrabroadband_2021, kim_integrated_2025, shi_integrated_2026, jiao_electrically_2025}, heralded quantum interference \cite{kuttner_heralded_2026, kellner_counter-propagating_2026}, squeezed light generation \cite{nehra_few-cycle_2022, karnik_18-db_2026}, and quantum frequency conversion \cite{wang_quantum_2023}.

\begin{figure*}[htbp]
  \centering
  \includegraphics[]{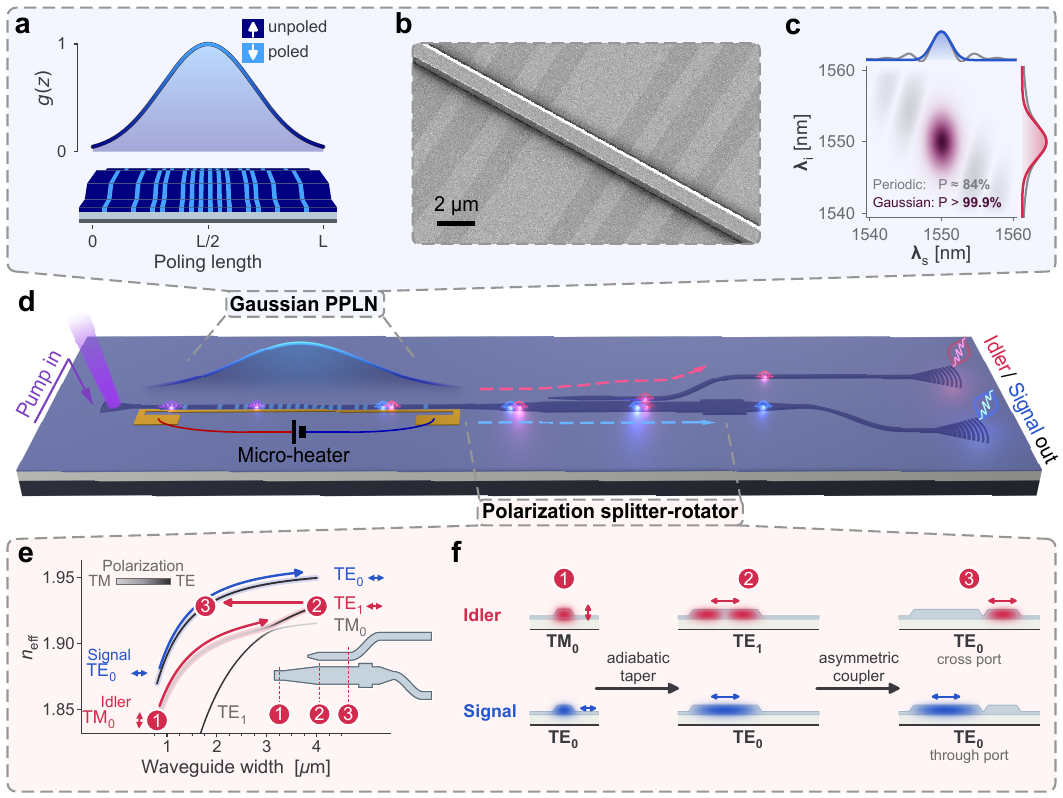}
  \caption{\textbf{Type-II source architecture with integrated polarization splitter-rotator.} \textbf{(a)} Nonlinearity profile $g(z)$ for deleted-domain Gaussian poling. \textbf{(b)} Scanning electron microscopy image of a deleted-domain poled waveguide. \textbf{(c)} Simulated joint spectral intensity for Gaussian Type-II SPDC. \textbf{(d)} Device schematic: Gaussian-poled waveguide with micro-heater, polarization splitter-rotator, and multimode-interferometer mode filter; near-VIS pump (purple), signal (blue), and idler (red). \textbf{(e)} Effective refractive indices versus waveguide width, showing the $\mathrm{TM_0}$--$\mathrm{TE_1}$ hybridization used in the adiabatic taper. \textbf{(f)} Simulated mode profiles before and after the adiabatic taper and after the asymmetric coupler.}
  \label{fig:1}
\end{figure*}

Although the TFLN platform has significantly matured, a suitable single-photon source for scalable quantum photonics, requiring high brightness, near-unity purity, deterministic photon separation, and spectral reconfigurability, is still missing.
TFLN quantum photonics has so far focused on Type-0 phase-matched SPDC, where signal and idler are produced in the same spatial mode.
This is the strongest nonlinear process in TFLN and has enabled ultra-bright photon-pair generation and high levels of on-chip squeezing \cite{ma_ultrabright_2020, nehra_few-cycle_2022, karnik_18-db_2026}; however, the signal and idler possess strong spectral correlations, meaning the fields are entangled in many spectral modes.
Recent demonstrations of more complex phase-matching protocols, including higher-order or counter-propagating modes, have achieved deterministic spatial separation of the generated photons; however, these approaches were non-degenerate, and either limited in splitting fidelity and brightness or fundamentally capped to sub-unity heralded photon purity \cite{wang_-chip_2026, kellner_counter-propagating_2026}.
In contrast, Type-II SPDC sources on TFLN, where the signal and idler photons are generated in different polarization modes, have shown high heralded purities owing to the birefringence of lithium niobate and engineering of the geometric dispersion in integrated waveguides.
However, this approach suffered from the inability to deterministically separate the photons, and the sensitivity of the phase matching to the waveguide geometry made it impossible to achieve degenerate and reproducible photon spectra \cite{xin_spectrally_2022, kuttner_heralded_2026}.

\begin{figure*}[htbp]
  \centering
  \includegraphics[]{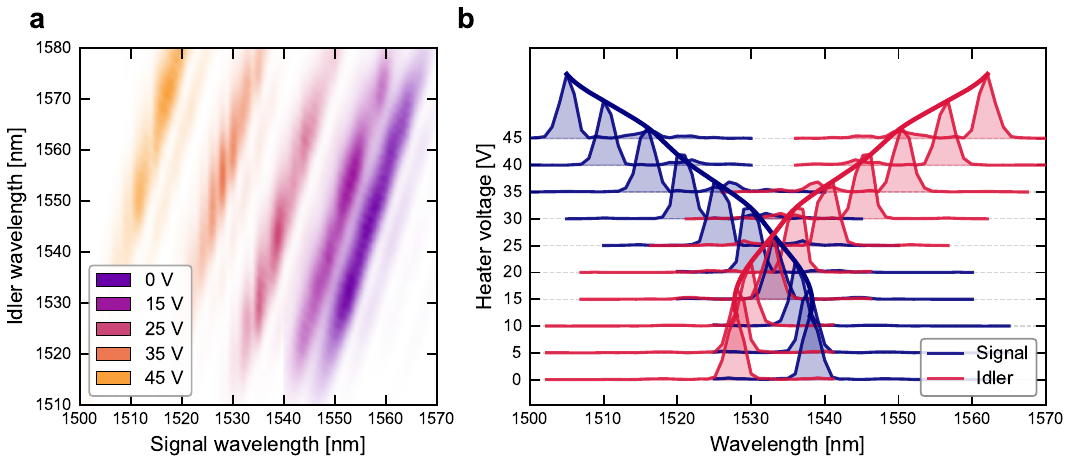}
  \caption{\textbf{Thermal tuning of the Type-II phase matching.} \textbf{(a)} Measured sum-frequency generation intensity ($\propto |\mathrm{PMF}|^2$) of the Gaussian Type-II process at different micro-heater bias voltages. \textbf{(b)} Inferred tunability of the signal and idler spectra at different heater voltages, assuming a fixed-wavelength continuous-wave pump.}
  \label{fig:2}
\end{figure*}

Here, we show that the cross-polarization and birefringence of TFLN not only enable high-purity heralded photon generation, but can also be leveraged for deterministic photon separation and wide thermal tunability.
We present a heralded single-photon source employing Gaussian-poled Type-II SPDC with integrated thermal tunability and an on-chip polarization splitter-rotator (PSR) that separates signal and idler into independent waveguides and converts the TM-polarized photon to TE, opening the possibility for on-chip quantum interference.
We achieve a pair-splitting fidelity of \SI{99.8}{\%}, with the extinction ratio of the idler port reaching \SI{39.1}{\dB}, all while maintaining a high coincidence-to-accidental ratio (CAR) and source brightness of 8915 and \SI{9.32}{\MHz/\mW}, respectively.
Furthermore, we measure heralded photon purities of \SI{93.3(9.0)}{\%}, and Hong--Ou--Mandel quantum interference with a visibility reaching \SI{93.3(0.3)}{\%}.
Finally, we demonstrate wide spectral tunability, showing not only a shift of the degeneracy wavelength of \SI{73}{\nm} via thermal tuning, but also independent control of the signal and idler spectra over a wavelength range exceeding the full C-band.

\section{Results}

At the heart of our device architecture lies the integration of a high-purity SPDC source, generating photon pairs with as little spectral correlation as possible for scalable, multi-photon quantum information protocols.
For this, we rely on Gaussian-poled Type-II SPDC, which has been the workhorse in bulk quantum photonics \cite{dixon_spectral_2013, tambasco_domain_2016, graffitti_independent_2018}.
Bulk optics Type-II SPDC sources such as periodically poled potassium titanyl phosphate \cite{evans_bright_2010, harder_optimized_2013} rely on material dispersion alone to dictate the phase matching, whereas geometric dispersion in TFLN sources provides another degree of freedom.
We fabricate our photonic integrated circuit in a \SI{600}{nm} $x$-cut lithium niobate thin film on a \SI{2}{\um} buried oxide.
In integrated TFLN Type-II SPDC, the generated signal and idler photons are cross-polarized and therefore experience different dispersion properties due to geometric dispersion and material birefringence.
This allows us to tune the angle of the phase-matching function (PMF) via dispersion engineering of the waveguide geometry, which is the most important metric influencing the spectral correlations of the generated photon pairs \cite{graffitti_design_2018}.
However, Type-II SPDC alone is not sufficient to achieve very high purities, since the standard approach of periodic poling yields a PMF with sinc-like spectral sidelobes, which inherently introduce spectral correlations between signal and idler photons.
This is because the spectral properties of the PMF are given by the waveguide dispersion, as well as the Fourier transform of the effective nonlinearity profile $g(z)$, which is a top-hat in the case of periodic poling.
In order to remove these sidelobes, we employ a deleted-domain approach, where the nonlinearity profile is modulated with a Gaussian, as illustrated in Fig.~\ref{fig:1}(a) and shown in Fig.~\ref{fig:1}(b).
From the joint spectral intensity simulation shown in Fig.~\ref{fig:1}(c), it is visible that the sidelobes caused by periodic poling are strongly suppressed with the Gaussian approach, elevating the purity from \SI{84}{\%} to over \SI{99.9}{\%}, without any filtering.

Beyond enabling control over the PMF due to the different dispersion of the extraordinary refractive index, influencing the TE-polarized (horizontal) signal mode, and the ordinary index, primarily seen by the TM-polarized (vertical) pump and idler, the two refractive indices also react vastly differently to changes in temperature \cite{moretti_temperature_2005, kuttner_cryogenic_2026}.
This allows us to tune the phase matching between these three tones over an exceptionally broad range via thermal biasing of the waveguide with an on-chip micro-heater, enabling post-fabrication reconfigurability of the phase-matching spectrum and compensation of fabrication-induced phase mismatch in the poled waveguide \cite{kuttner_cryogenic_2026, xin_wavelength-accurate_2025}.

\begin{figure*}[htbp]
  \centering
  \includegraphics[]{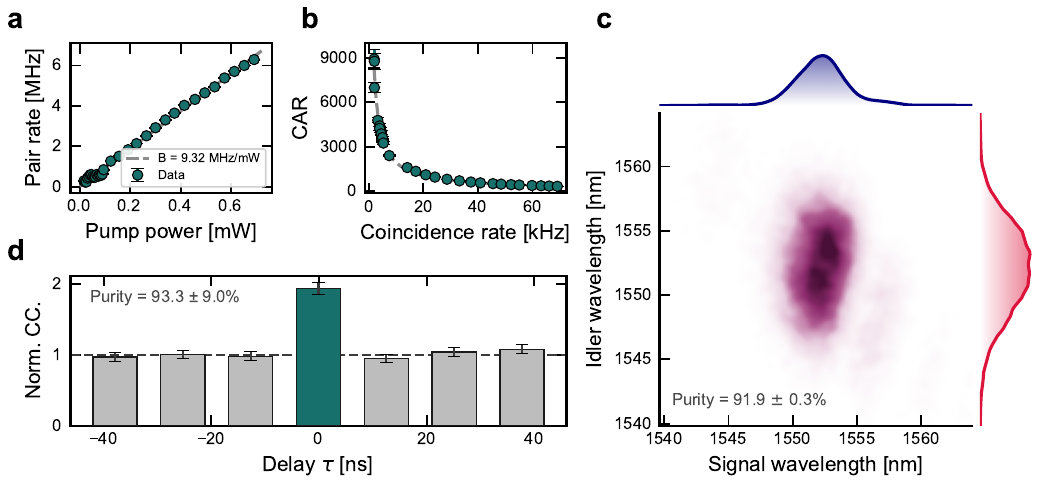}
  \caption{\textbf{Source brightness, CAR, and spectral purity.} \textbf{(a)} Photon-pair generation rate versus pump power; a linear fit gives a source brightness of \SI{9.32}{\MHz/\mW}. \textbf{(b)} Coincidence-to-accidental ratio (CAR) versus coincidence rate, with a maximum CAR of \num{8915 \pm 610}. \textbf{(c)} Measured joint spectral intensity; the purity inferred from the $\sqrt{\mathrm{JSI}}$ is \SI{91.9(0.3)}{\%}. \textbf{(d)} Unheralded autocorrelation of the signal photons, indicating a purity of \SI{93.3(9.0)}{\%}.}
  \label{fig:3}
\end{figure*}

The full device design is shown schematically in Fig.~\ref{fig:1}(d), where the purple input beam represents a near-visible (near-VIS) pump, and the path of generated signal and idler photons can be traced through the device by following the blue (signal) and red (idler) wavepackets.
First, they are generated in the Gaussian-poled waveguide section; from there, the photons travel through the other main component of the layout: the polarization splitter-rotator (PSR).
It is composed of three core structures: a three-stage adiabatic taper, which rotates the polarization of the idler mode; an asymmetric coupler, which separates the rotated idler from the signal photon; and a multimode interferometer (MMI), which acts as a mode filter \cite{dai_novel_2011, luo_high-performance_2021, wang_efficient_2021}.
The idler photon is initially generated in the fundamental \TMzero mode of a narrow waveguide; when increasing the width of that waveguide, the \TMzero mode hybridizes with a higher-order \TEone mode, as seen in Fig.~\ref{fig:1}(e).
By carefully engineering this taper section, we can design for high-fidelity conversion, thereby rotating the polarization of the idler.
The fundamental \TEzero mode of the signal photon, however, does not experience any mode crossing and therefore stays in its initial mode.
To separate the idler from the signal, we choose the width of the waveguides of the asymmetric coupler so the idler higher-order \TEone mode matches the fundamental \TEzero mode of the narrower cross waveguide, which ensures coupling between these two modes.
Thus, we end up with the signal and idler photons in two separate waveguides, both in the fundamental mode and with TE polarization.
This is not only advantageous in order to separate the generated photons, but also for further control and on-chip routing, as it is generally most efficient to work with TE polarization in $x$-cut TFLN \cite{zhu_integrated_2021}.
Figure~\ref{fig:1}(f) shows the waveguide cross-section field profile of the signal and idler modes while propagating through the device, with cuts before and after the adiabatic taper, and after the asymmetric coupler.
On the signal port, a final 1$\times$1 MMI, which is optimized to transmit \TEzero while suppressing higher-order modes, filters any residual \TMzero or \TEone idler photons that are not converted or coupled off.

We characterize the Type-II PMF of the source via sum-frequency generation by propagating two swept-wavelength lasers backwards through the TFLN chip and detecting the generated near-VIS light.
From the measured PMF we can infer a purity of \SI{90.5}{\%}, assuming a Gaussian pump with matched bandwidth, which is primarily limited by an asymmetry in the sidelobe suppression due to non-perfect poling period adaptation following the LN film thickness variations \cite{chen_adapted_2024}.
Furthermore, we repeat the characterization of the PMF for multiple thermal bias points, given by the applied voltage to the micro-heater, as seen in Fig.~\ref{fig:2}(a).
To quantify the amount of spectral shift, we track the degeneracy point, where signal and idler tones of the same wavelength phase-match, and observe a blue shift of \SI{73}{\nm}.
Using a calibration device, we estimate a corresponding effective waveguide temperature sweep from room temperature to about \SI{130}{\degreeCelsius}, which in turn corresponds to a degeneracy wavelength tuning of \SI{0.7}{\nm/\K}.
In Fig.~\ref{fig:2}(b) we plot the inferred signal and idler spectra of another device on the same chip, highlighting the ability to tune the Type-II SPDC source into and out of degeneracy.

\begin{figure*}[htbp]
  \centering
  \includegraphics[]{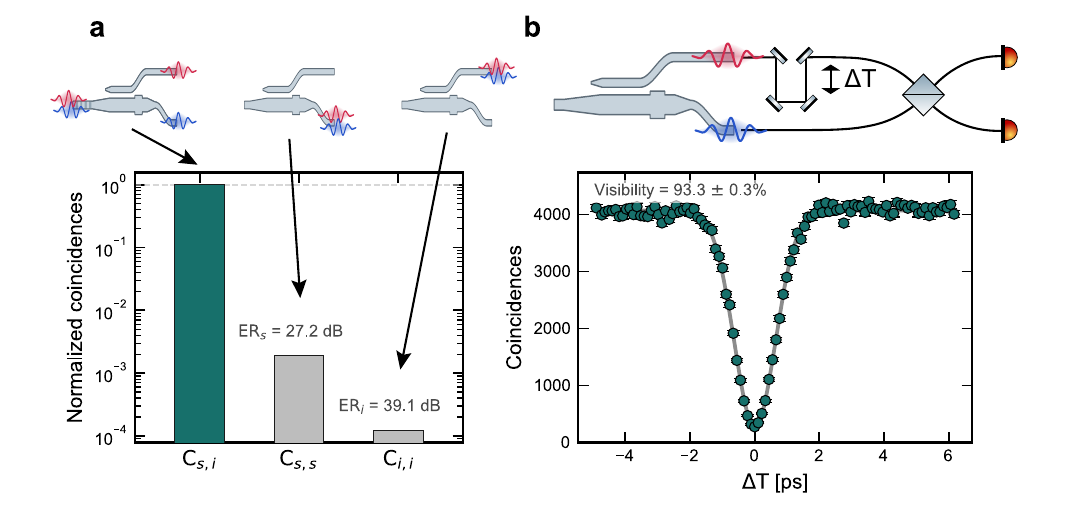}
  \caption{\textbf{Deterministic pair splitting and quantum interference.} \textbf{(a)} Coincidences for correctly split pairs ($\mathrm{C_{s,i}}$) and for both photons in the signal ($\mathrm{C_{s,s}}$) or idler port ($\mathrm{C_{i,i}}$), suppressed by \SI{27.2}{\dB} and \SI{39.1}{\dB}, respectively; $F=\SI{99.8}{\%}$. \textbf{(b)} Hong--Ou--Mandel interference between signal and idler after the polarization splitter-rotator, with a visibility of \SI{93.3(0.3)}{\%}.}
  \label{fig:4}
\end{figure*}

We first performed Type-II SPDC with a continuous-wave (CW) near-VIS pump laser.
The photons are coupled off-chip into optical fibers, a longpass filter rejects the pump, and superconducting nanowire single-photon detectors (SNSPDs) record coincidence events on a time tagger.
We measured an on-chip source brightness of \SI{9.32}{\MHz/\mW}, as seen in Fig.~\ref{fig:3}(a).
Furthermore, we extracted a maximal CAR of \num{8915} with a clear inversely proportional scaling with respect to the measured coincidence rate, as visible from Fig.~\ref{fig:3}(b).
We then switched the pump operation to a pulsed Ti:sapphire source, which we spectrally filtered to a full width at half maximum (FWHM) of \SI{2.5}{\nm} to match the bandwidth of the PMF, ensuring the highest possible spectral purity.
With the pulsed pump laser, we measured the joint spectral intensity (JSI) via time-of-flight spectroscopy on the generated signal and idler photons.
To this end, we used a dispersive fiber equaling the dispersion of \SI{30}{\km} of telecom fiber, temporally broadening the photons relative to their spectra, and then constructed a 2D histogram of the detection time of the signal and idler relative to the pump trigger.
Figure~\ref{fig:3}(c) shows the reconstructed JSI in wavelength space, with the respective spectra of the signal and idler projections.
We observe minimal correlations between the signal and idler photons, underlined by a spectral purity of \SI{91.9(0.3)}{\%} calculated from the $\mathrm{\sqrt{JSI}}$ via singular value decomposition.
The asymmetry of the JSI is given by the \SI{72}{\degree} angle of the phase-matching function, which is set by the dispersion engineering of the poled waveguide, balancing a trade-off between
achievable spectral purities, thermal tunability range, and bandwidths of the generated photons.
With a pulsed pump laser, this would result in signal and idler having different bandwidths; however, with a CW pump the photons have the same bandwidth.
As the JSI does not contain phase information, we verified the purity of the source by unheralded autocorrelation.
For this measurement, we set the thermo-optic bias and pulsed pump wavelength to produce non-degenerate photon pairs, enabling us to use a bandpass filter in the signal arm of the source after the chip to prevent idler photons from polluting the measurement.
The signal photons are then routed to a fiber beamsplitter, and we recorded the coincidence histogram shown in Fig.~\ref{fig:3}(d) with a central peak of \SI{1.933(90)}{} corresponding to a purity of \SI{93.3(9.0)}{\%}.
Our characterization shows the PMF, JSI, and unheralded autocorrelation measurements yield similar and high-purity outcomes.

We characterized the performance of the PSR by generating pairs of photons using a CW pump laser.
The generated photons should split at the PSR, with all the idler photons exiting the top port of the device and all the signal photons exiting the bottom port.
To verify this, we measure three different output configurations: coincidences between signal and idler in the lower signal port $\mathrm{C_{s,s}}$, coincidences between signal and idler in the upper idler port $\mathrm{C_{i,i}}$ and coincidences between signal and idler in their intended output ports $\mathrm{C_{s,i}}$.
With this approach, we can define the splitting fidelity as
\begin{equation}
    F = \frac{C_{s,i}}{C_{s,i} + 2 C_{s,s} + 2C_{i,i}},
    \label{eq:fidelity}
\end{equation}
where $\mathrm{C_{s,s}}$ and $\mathrm{C_{i,i}}$ are determined using a fiber beamsplitter after the chip and therefore have an additional factor of two.
Figure~\ref{fig:4}(a) shows the relative coincidence rates for $\mathrm{C_{s,i}}$, $\mathrm{C_{s,s}}$ and $\mathrm{C_{i,i}}$.
We record a \SI{27.2}{\dB} suppression of the $\mathrm{C_{s,s}}$ output, which is limited by idler photons that are either not converted from \TMzero to \TEone or not coupled in the asymmetric directional coupler, and are not filtered by the final MMI.
$\mathrm{C_{i,i}}$ on the other hand has a suppression of \SI{39.1}{\dB}, indicating that the originally \TEzero signal photon is not coupled to the idler output, which is consistent with the design.
The splitting fidelity is measured as $F=\SI{99.8}{\%}$, and the additional loss of the PSR for the signal and idler ports is measured as \SI{2}{\%} and \SI{47}{\%}, respectively.
Since the loss on the signal arm is low, this makes the operation as an idler-heralded photon source particularly attractive, allowing for a high heralding efficiency.
The asymmetric loss is an indication of the \TMzero idler photon having imperfect conversion and coupling in the PSR.
This is likely due to a slight difference in the effective indices of the \TEone mode in the initial waveguide and the \TEzero in the cross waveguide of the asymmetric coupler, which limits the maximal coupling between these modes, as well as a not perfectly optimized coupling length of the coupler itself.

We make use of the high-fidelity photon splitting to perform quantum interference between the generated signal and idler photons.
For this, we set a near-VIS CW pump laser to produce degenerate photons.
The photons are separated on-chip by the PSR and coupled out into optical fibers using grating couplers.
A tunable delay is applied to the idler photon, and both signal and idler are incident on a 50:50 beamsplitter.
When sweeping the fiber delay line, we can observe a clear Hong--Ou--Mandel interference dip, with a visibility of \SI{93.3(0.3)}{\%}, centered around the equal arrival time of the photons \cite{hong_measurement_1987, luo_nonlinear_2019}, as seen in Fig.~\ref{fig:4}(b).
Beyond pump rejection, no additional filtering is used after the chip, and the slight reduction in visibility is likely due to the remaining sidelobe in the PMF, as can be observed in Fig.~\ref{fig:2}(a), caused by imperfect Gaussian poling.
Nevertheless, we verify the generation of indistinguishable photons via SPDC and the performance of the PSR with little background pollution from photons exiting the same output port.

\begin{figure}[htbp]
  \centering
  \includegraphics[width=\linewidth]{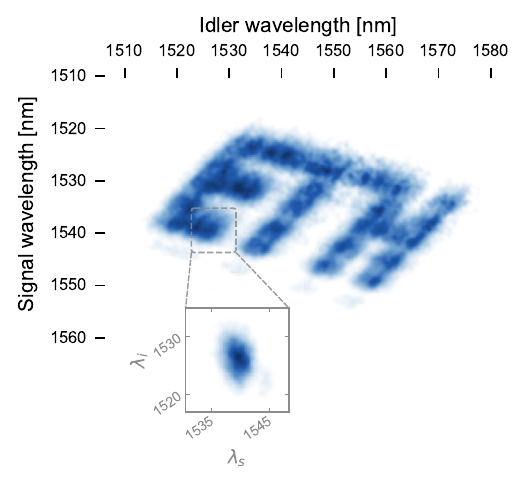}
  \caption{\textbf{Spectral reconfigurability of the source.} Composite of 30 separately measured JSIs at different pump spectra and heater biases.}
  \label{fig:5}
\end{figure}

\section{Discussion}

While birefringence and mode mixing are often considered a challenge for integrated photonic devices, we capitalize on these inherent properties of TFLN waveguides by leveraging the polarization degree of freedom in our Type-II SPDC source architecture.
We implemented dispersion-engineered Gaussian Type-II phase matching, thereby achieving high heralded photon purity, similar to previously demonstrated sources in TFLN \cite{xin_spectrally_2022, kuttner_heralded_2026, wang_-chip_2026, kellner_counter-propagating_2026}, while maintaining high brightness and photon degeneracy.
Furthermore, we use the generation of single photons in orthogonally polarized modes to deterministically separate them via a polarization splitter-rotator, which demonstrates some of the highest performance among the existing state-of-the-art TFLN implementations, with a splitting fidelity of \SI{99.8}{\%} and port extinction ratios up to \SI{39.1}{\dB}.
Since both photons are generated directly in the fundamental \TEzero and \TMzero modes, the measured extinction is not negatively impacted by pollution of the input polarization of an external fiber or grating coupler, which can be a limiting factor in classical PSR characterization.
This approach leaves us with signal and idler photons in separate waveguides, but each in the fundamental \TEzero mode, which is ideal for large-scale TFLN circuits including multiple sources and electro-optic phase shifters \cite{wang_integrated_2018}.
Finally, we combine our Type-II SPDC source with the polarization splitter and an optimized micro-heater for thermal biasing of the nonlinear source.
This allows us to showcase broadband spectral tunability of the phase-matching spectrum of the source.
To further underline the capabilities of spectral reconfigurability, we perform a measurement of 30 individual JSIs at different combinations of pump spectrum and heater bias, allowing us to generate arbitrary compositions of generated photon spectra, as illustrated in Fig.~\ref{fig:5}.

Future work should focus on reducing the loss of the idler port, for example by optimizing the asymmetric coupler parameters or by employing an adiabatic coupler design \cite{song_fully_2023, li_broadband_2025}.
The spectral purity of the Gaussian-poled Type-II source can be improved with a refined poling adaptation process that more accurately compensates for slight phase-matching shifts due to film thickness variations \cite{chen_adapted_2024, xin_wavelength-accurate_2025}.
This, combined with a more advanced algorithm based on sub-coherence-length poling \cite{graffitti_pure_2017, graffitti_independent_2018, tambasco_domain_2016}, could elevate the achievable purities to near unity.
To further increase the spectral tunability of the source via thermal biasing, a micro-heater made out of a material that can sustain higher temperatures could allow for a larger tunability. More practically, broadband edge couplers \cite{he_low-loss_2019} would allow probing a larger spectral range than the grating couplers used here.

Our demonstrated architecture combines some of the most desirable properties of a photon-pair source for quantum photonic applications: high heralded purity, high-fidelity separation of the generated photons, large spectral reconfigurability, as well as high brightness and CAR.
This type of source could be used to substantially improve TFLN integrated quantum photonic demonstrations which thus far relied on probabilistic photon separation \cite{finco_time-bin_2024, maeder_programmable_2026, kuttner_heralded_2026}, spectral filtering for high purity \cite{meyer-scott_limits_2017}, as well as large device sweeps to find suitable spectral candidates \cite{xin_wavelength-accurate_2025}, thereby significantly increasing the yield of fabricated devices.
In particular, towards multi-source interference \cite{paesani_near-ideal_2020}, the ability to deterministically separate the photons not only boosts the count rate but can also be used to generate entanglement \cite{sansoni_two-channel_2017, jiao_electrically_2025, kim_integrated_2025}.
Furthermore, the ability to remap the phase matching could enable multi-user quantum communication \cite{joshi_trusted_2020} and spectral matching of independent devices, which is indispensable for large-scale systems \cite{li_advancing_2024}.

\section{Methods}

\subsection{Fabrication}

The measured samples are fabricated from a commercial 4-inch $x$-cut TFLN wafer which consists of a \SI{600}{\nm} thick lithium niobate film, on a \SI{2}{\um} thick buried oxide layer on a silicon handle.
As the initial step, we map out the film thickness of the sample, to appropriately modulate the poling period at the location of our devices \cite{chen_adapted_2024}. After this, we pattern the poling electrodes using electron beam lithography and perform a Cr metal evaporation followed by a lift-off process.
We spin an electrically isolating resist on our sample to counteract any discharge over air, before applying high-voltage pulses to perform the domain inversion following an adapted Gaussian pattern.
After stripping the electrodes, we perform another step of electron beam lithography using a hydrogen silsesquioxane resist, patterning our optical geometries.
These patterns are transferred into the lithium niobate film via physical $\mathrm{Ar}$ ion etching, with etch redeposition removed by cleaning the sample in a heated KOH bath followed by the removal of any remaining mask using buffered HF.
Before fabricating the gold micro-heaters via electron beam lithography, electron beam metal evaporation and a lift-off, the sample is annealed at \SI{500}{\degreeCelsius}.

\subsection{Phase-matching characterization}

We characterize the phase matching via sum-frequency generation to reconstruct the PMF.
For this we couple to both ports of the PSR side of the device using a fiber array of polarization-maintaining telecom fibers (PM15-U25D).
The slow axes of the fibers in the array are horizontally oriented; thus, we can ensure TE mode excitation when coupling two independently sweepable telecom lasers to the chip for both the signal (Toptica CTL 1500) and idler (Keysight N7776C) modes.
While the TE signal passes the PSR backwards, the TE idler is rotated to a TM mode and coupled into the same waveguide as the TE signal.
From there a TM near-VIS pump mode is generated in the Gaussian-poled waveguide section, at specific combinations of signal and idler wavelengths, which is then coupled off-chip into a single SMF28 fiber.
The remaining telecom light is filtered off using a 780/1550 wavelength-division multiplexer (OzOptics) and detected using an InGaAs photodetector (Keysight N7744C) synchronized to the idler laser.
The idler laser is swept with a step size of \SI{10}{\pm} and the generated near-VIS light is recorded.
This sweep is repeated multiple times, each time changing the fixed signal-laser wavelength by \SI{1}{\nm}, which allows us to reconstruct the PMF.
We redo this PMF measurement for multiple different micro-heater bias voltages, allowing us to observe a clear spectral shift of the phase matching.
The recorded $\mathrm{|PMF|^2}$ is post-processed by applying a Gaussian kernel (FWHM \SI{1.5}{\nm}) along the finely sampled idler axis to remove measurement noise.
To extract an estimated spectral purity we perform singular value decomposition on an estimated $\mathrm{\sqrt{JSI}}$, using an assumed Gaussian pump spectrum with optimized bandwidth (\SI{2.65}{\nm} FWHM).

\subsection{CW pumped source}

For the measurements of the brightness, CAR, splitting fidelity, and HOM interference, we pump the source with a CW tunable near-VIS laser (Toptica CTL 780) illuminating the input grating coupler with an angled fiber, after rotating the polarization via a polarization controller (Thorlabs MPC320) to maximize TM coupling.
While we sweep the pump wavelength for the characterization of the PSR splitting fidelity, we fix the wavelength of the pump to \SI{774}{\nm} for the measurements of brightness, CAR, and HOM interference in order to operate in a degenerate regime, without thermal shifting of the source.
To measure the brightness and CAR of the source at low pump powers, the laser is attenuated via a 99/1 splitter (Thorlabs), which allows us to reach on-chip pump powers as low as \SI{17}{\uW}.
For the measurements of the brightness and CAR of the source, the generated photons are directly coupled off-chip via a fiber array of polarization-maintaining fibers, the remaining pump light is removed via \SI{830}{\nm} longpass filters (Semrock BLP01-830R), before the photons are detected by commercial SNSPDs (Single Quantum Eos CS), where the timing events are recorded via a time tagger device (Swabian Time Tagger Ultra).
For the splitting fidelity characterization, we directly detect the signal and idler outputs as a baseline, but also perform two more measurements with a fiber beamsplitter (Thorlabs PW1550R5A2) connected to either the signal or idler port, where we then record coincidences between the two output ports of the splitter, giving us information about incorrectly split photon pairs.

For the HOM interference measurements we place a tunable fiber delay line (OzOptics) at the idler output port, before interfering the signal and idler photons at a fiber beamsplitter, filtering off the pump and detecting the coincidences between the two output ports of the beamsplitter.
When sweeping the relative delay between the arrival time of the signal and idler photons we can clearly observe a reduction in the coincidence rate due to photon bunching, when they arrive at the beamsplitter at the same time.

\subsection{Pulsed pumped source}

For the measurements of the joint spectral intensity (JSI) and the unheralded autocorrelation we pump the device using a femtosecond-pulsed Ti:sapphire laser (Spectra Physics Mai Tai HP DS) with a repetition rate of \SI{80}{\MHz} at a center wavelength around \SI{775}{\nm} and with a bandwidth of \SI{6.6}{\nm}.
In order to achieve high spectral purities, the bandwidth of the pulsed laser needs to be matched to the bandwidth of the PMF; we achieve this by spectrally filtering the laser using two rotated bandpass filters (ThorLabs FBH780-10).
When increasing the angle of incidence (AOI) of these filters, their spectral transmission blue-shifts, which we use to filter out a narrower spectrum by defining the upper cutoff wavelength via the more rotated filter, and the lower cutoff wavelength via the less rotated one.
Both filters are mounted on a set of electronically rotatable stages, which enables us to map out a database of filtered spectral pulse shapes over a wide range of central wavelengths and bandwidths, and allows us to quickly shift the spectral properties of the pulse as required.
The filtered pulses next pass a half-wave plate for polarization control and are then coupled into an SMF28 fiber, where the output of that fiber is cleaved and placed on top of the input grating couplers of the device.
The near-VIS pulses pump SPDC on-chip, generating signal and idler photon pairs, which are then separated in the PSR and coupled off-chip using a PM fiber array, and any remaining pump light is removed via \SI{830}{\nm} longpass filters.

For the JSI measurements, the remaining telecom photons are heavily dispersed in high-dispersion fiber, yielding a temporal broadening of their pulses of about \SI{0.5}{\ns/\nm}, and then detected by SNSPDs.
We record a 2D histogram between the detection events of dispersed signal and idler pulses, conditional on the pump laser's trigger, which we then transform according to the known amount of dispersion of the fibers used.
This allows us to reconstruct the JSI with a bin width of around \SI{50}{\pm}, which we smooth with a Gaussian kernel (FWHM \SI{0.7}{\nm}) to suppress shot noise before estimating the purity from the $\mathrm{\sqrt{JSI}}$ via singular value decomposition.
Additionally, we contact the micro-heater of the measured device via two electrical probe needles, and use a DC voltage source (Keysight E36106A) to thermally shift the PMF, and thereby the JSI.
By combining this approach with the wide tunability of the central wavelength of the pump filtering setup, we are able to measure multiple different JSIs over a large range of achievable signal and idler wavelength configurations.

For the unheralded autocorrelation measurements, we outcouple the signal photons from the signal port, remove any remaining pump via a longpass filter and additionally filter the output with a \SI{20}{\nm} telecom bandpass filter to remove any idler leakage, before inputting them into a port of a fiber beamsplitter.
We then record a bidirectional histogram between the two output ports of the beamsplitter.
From the ratio of the central peak to the side peaks, spaced by \SI{12.5}{\ns}, given by the laser repetition rate, we can extract the purity, where we used an integration window of \SI{500}{\ps} around these peaks, to minimize noise contributions.

\subsection*{Data availability}

The raw data presented in this study are available from the authors upon reasonable request.

\subsection*{Competing interests}

The authors declare no competing financial or non-financial interests.

\subsection*{Author Contributions}

T.K. fabricated the devices and wrote the original draft of the manuscript. T.K. and M.B. simulated and designed the device, performed the optical measurements, and analyzed the data. T.K., R.J.C., and R.G. supervised the project. All authors contributed to revising the manuscript.

\subsection*{Acknowledgments}

We acknowledge support for the characterization of our samples from the Scientific Center of Optical and Electron Microscopy ScopeM and from the cleanroom facilities BRNC and FIRST of ETH Zurich.
R.J.C. and T.K. acknowledge support from the Swiss National Science Foundation under the Ambizione Fellowship Program (Project Number 208707).

\bibliography{references_final}

\end{document}